\documentclass[a4paper,11pt]{article}
\usepackage{jinstpub} 
\usepackage{lineno}
\usepackage{xcolor}
\usepackage{siunitx}
\DeclareSIUnit\electron{e\ensuremath{{}^{-}}}
\DeclareSIUnit\NIEL{1\,MeV\,n\ensuremath{{}_{\text{eq}}}\,cm\ensuremath{{}^{-2}}}

\title{\boldmath Characterisation of pixel test structures for the ALICE 3 Inner Tracker}

\author[a,b]{I. Hobus}

\collaboration[c]{on behalf of the ALICE collaboration}

\affiliation[a]{Nikhef, Amsterdam, The Netherlands}
\affiliation[b]{University of Amsterdam, Amsterdam, The Netherlands}

\emailAdd{isish@nikhef.nl}

\abstract{A major upgrade of the ALICE experiment is foreseen for Run 5 of the LHC. The new retractable Vertex Detector (VD) is a crucial component of the upgraded experiment and will achieve an unprecedented pointing resolution owing to its close proximity to the interaction point, with three layers installed inside the beam pipe, in combination with a low material budget. Monolithic active pixel sensors are ideally suited, yet require significant research and development to meet the combined requirements in position and time resolution as well as radiation hardness, all while limiting the power consumption. In addition, the desired position resolution of \qty{2.5}{\micro\meter} and, thus, a pixel pitch of \qty{10}{\micro\meter} requires an unprecedented integration density. To this end, small-pitch prototypes are characterised in view of charge collection properties to pave the way towards a pixel chip targeting the requirements of the ALICE 3 Vertex Detector. A second variant of the pixel chip will be adapted to the needs of the tracker layers (barrel and forward disks) surrounding the VD up to a radius of \qty{80}{\centi\meter}.

In this contribution, the pixel chip requirements and design concepts for the vertexing and tracking layers will be presented. Particular focus will be given to the characterisation of prototypes to validate the required technological steps towards ALICE 3, including laboratory measurements and test beam campaigns.}


\begin{document}
\maketitle
\flushbottom
\section{ALICE 3 Tracker}
\begin{figure}[htbp]
    \centering
    \includegraphics[width=0.7\linewidth]{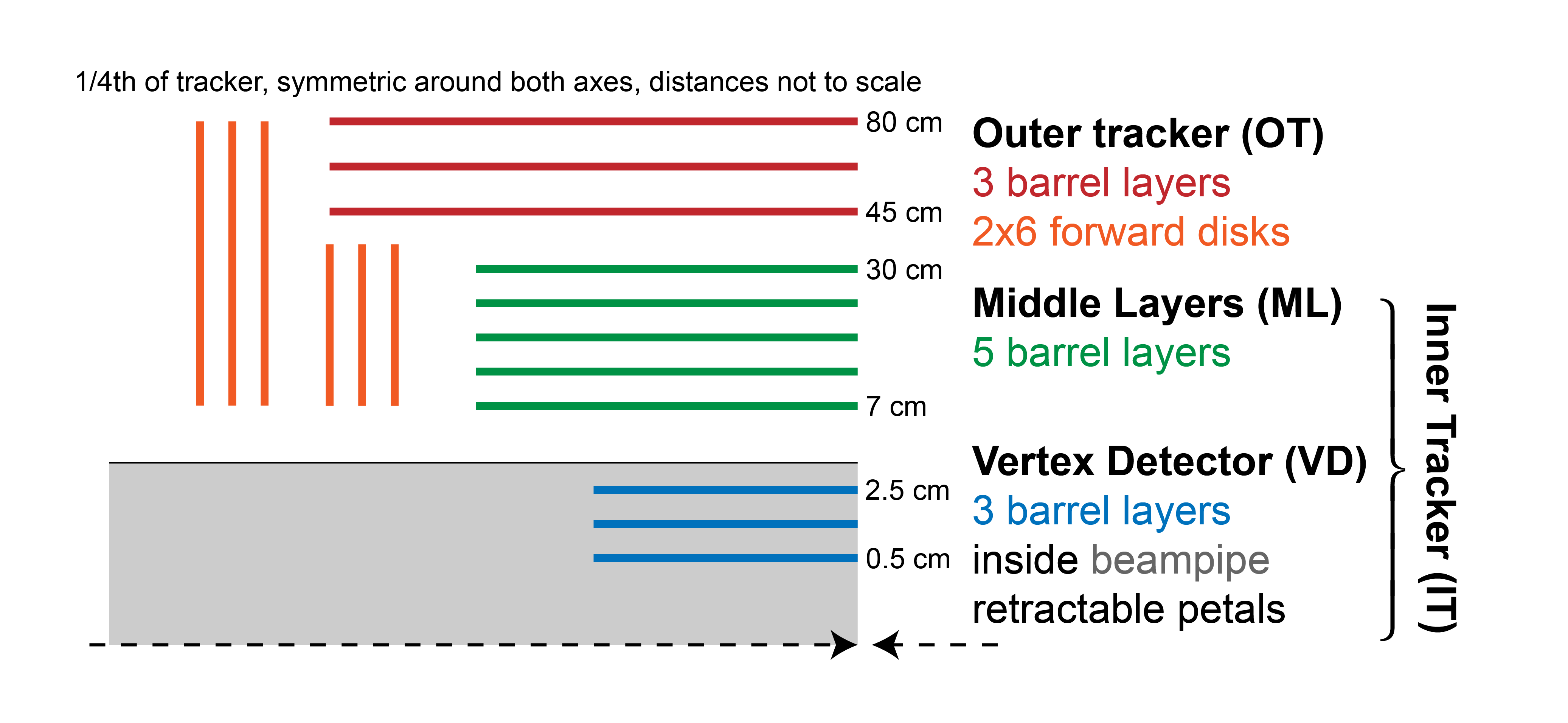}
    \caption{Layout of the ALICE~3 tracker, consisting of the Vertex Detector (VD) and the Middle Layers (ML), which form the Inner Tracker (IT), and the Outer Tracker (OT).}
    \label{fig:ALICE3_tracker}
\end{figure}

The ALICE experiment at the Large Hadron Collider (LHC) studies the quark--gluon plasma produced in heavy-ion collisions. For Run~5 a new detector, ALICE~3, is planned~\cite{LOI2022,scoping2025}. The physics programme requires a low-mass, all-silicon tracker with excellent pointing resolution and efficient tracking down to very low transverse momentum. The foreseen layout, shown in Figure~\ref{fig:ALICE3_tracker}, consists of an Inner Tracker (IT) and an Outer Tracker (OT)~\cite{triolo2026}.

The OT comprises three barrel layers and a total of 12 forward disks, six per side. The IT is further divided into the Middle Layers (ML) and the Vertex Detector (VD). The ML consist of five barrel layers with requirements similar to those of the OT, as summarised in Table~\ref{tab:tracker_req}.

\begin{figure}[htbp]
    \centering
    \includegraphics[width=0.7\linewidth]{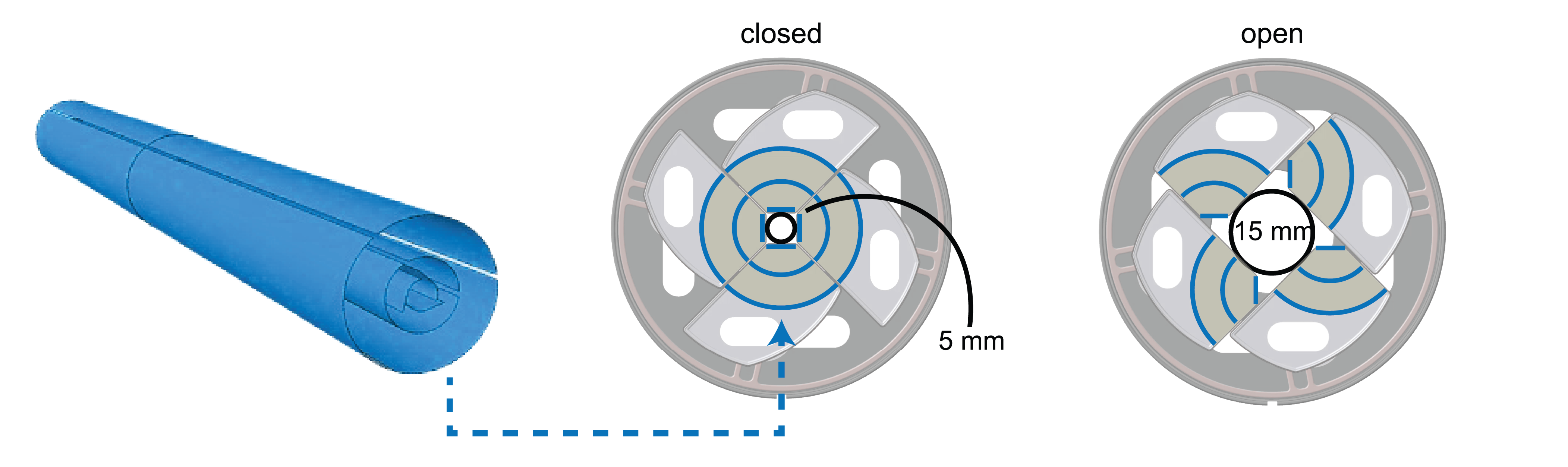}
    \caption{Layout of the ALICE~3 Vertex Detector (VD). Left: side view of the three barrel layers, showing the sensor area only. Middle: front view of the iris in the closed configuration (\qty{5}{\milli\meter} radius) used for data taking. Right: front view in the open configuration (\qty{15}{\milli\meter} radius) used during beam injection.}
    \label{fig:iris}
\end{figure}

\begin{table}[htbp]
    \centering
    \caption{The main design requirements of the ALICE~3 tracker subsystems.} 
    \label{tab:tracker_req}
    \smallskip
    \begin{tabular}{@{}l c c@{}}
        \hline
        & VD & ML/OT \\
        \hline
        Spatial resolution (\unit{\micro\meter})
            & \num{2.5}
            & \num{10} \\
        Power density (\unit{\milli\watt\per\centi\meter\squared})
            & \num{70}
            & \num{20}-\num{30} \\
        Hit rate (\unit{\mega\hertz\per\centi\meter\squared})
            & \num{100}
            & \num{1}/\num{0.1}\\
        \hline
    \end{tabular}
\end{table}
The VD comprises three barrel layers located inside the beam pipe, at a radius of a few millimetres from the beam axis. The layers consist of wafer-scale, bent Monolithic Active Pixel Sensors (MAPS), building on the technology developed for the ITS3 project~\cite{its32024}. To protect the sensors during beam injection, the VD is housed in a retractable iris structure (Figure~\ref{fig:iris}): its petals are opened to a radius of \qty{15}{\milli\meter} during injection and closed to \qty{5}{\milli\meter} once stable beams are declared and data taking can begin. Meeting these specifications within a very low material budget poses major challenges for powering, cooling and readout. The development of the sensors, from R\&D to production, is coordinated within the ALMIRA (ALICE~3 Monolithic Integrated tRacker ASICs) project~\cite{dallocco2026}.

\section{Analogue Pixel Test Structures}
The prototyping work presented here uses the Analogue Pixel Test Structure (APTS), a monolithic active pixel sensor produced in a \qty{65}{\nano\meter} CMOS imaging process. It comprises a $6\times6$ pixel matrix, of which only the inner $4\times4$ pixels are read out through analogue outputs, giving access to the full signal waveform. The APTS was originally developed for the ITS3 project~\cite{apts2024} and is now also used for prototyping and characterisation in view of the ALICE~3 trackers. For this purpose, sensors were irradiated with neutrons up to a non-ionising energy loss fluence of \qty{1e16}{\NIEL}.

\section{Low-temperature characterisation}
\subsection{Cooling setup}
\begin{figure}[htbp]
    \centering
    \includegraphics[width=0.5\linewidth]{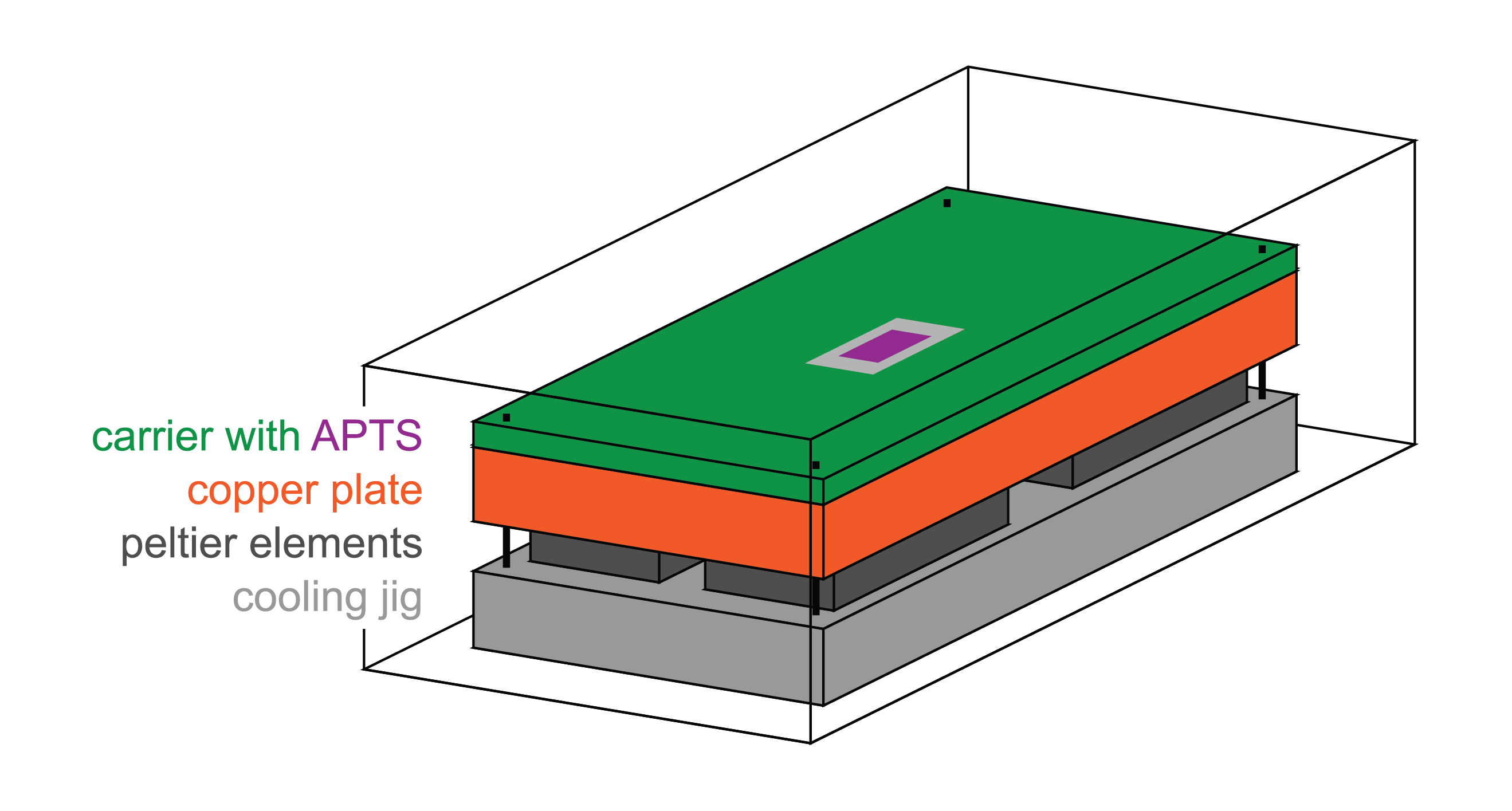}
    \caption{Cooling setup used for laboratory and test beam measurements.}
    \label{fig:cool_setup}
\end{figure}

A cooling setup was developed for measurements both in the laboratory and at test beams (Figure~\ref{fig:cool_setup}). Cooling is provided by four Peltier elements which, depending on the applied voltage, can bring the chip to temperatures as low as approximately \qty{-30}{\celsius}. Heat is transferred between the chip and the Peltier elements through a copper plate, milled to maximise the surface contact with the metal backside of the carrier to which the chip is glued. The Peltier elements are placed on a cooling jig through which cooling fluid is circulated by a chiller, ensuring active dissipation of their heat. The stack is held together by screws at each corner, which press the components together to ensure good thermal contact. It is enclosed in a box which is flushed with dry air to prevent condensation. The temperatures of the different components and the relative humidity are continuously monitored with PT100 sensors and a HIH-4000 series humidity sensor, respectively. To minimise the material in the beam path, both the stack and the box have openings aligned with the chip. The openings on both sides of the box are covered by a thin Mylar foil.

\subsection{Noise measurements}
\begin{figure}[htbp]
    \centering
    \includegraphics[width=0.5\linewidth]{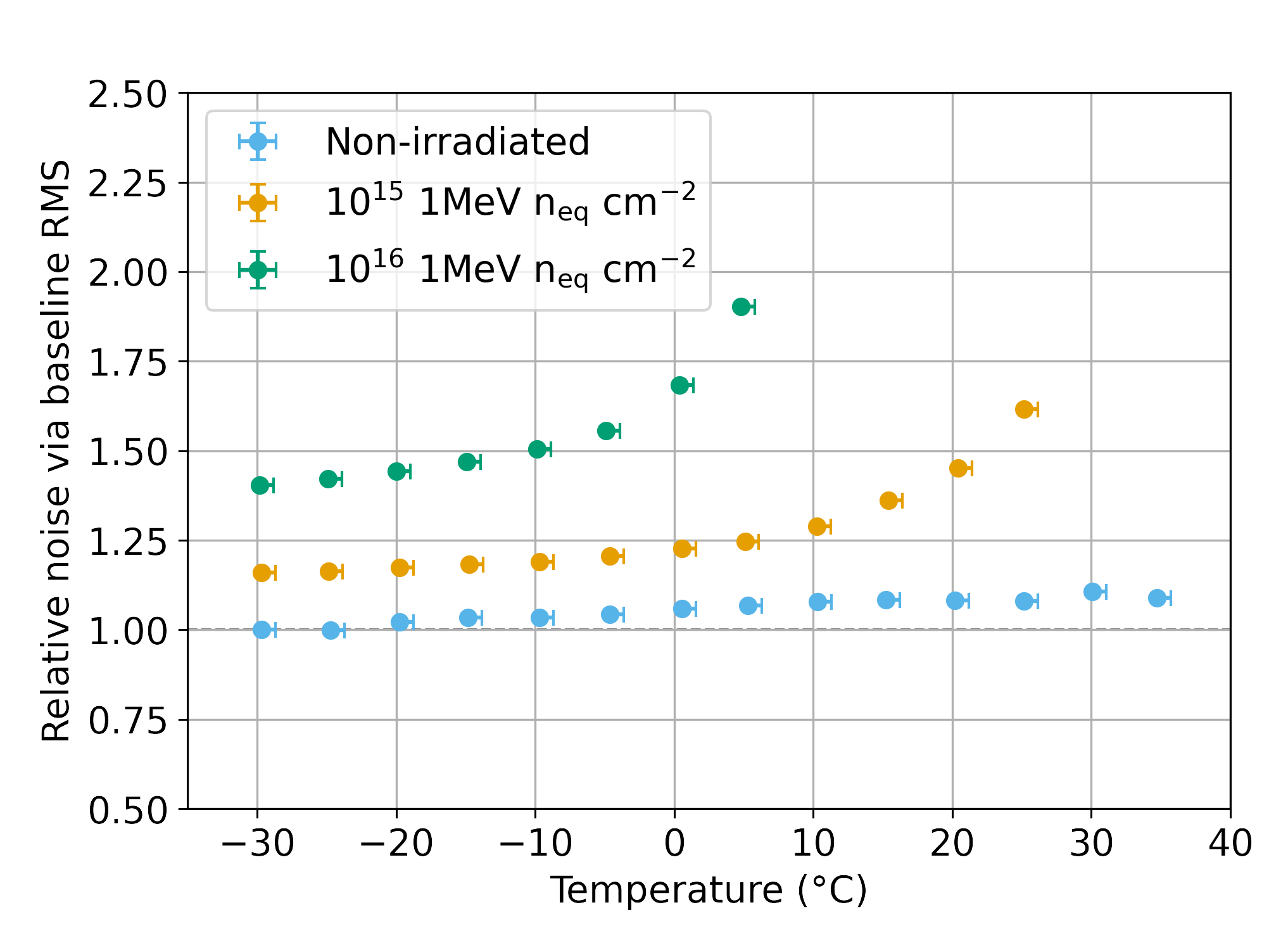}
    \caption{Noise as a function of temperature for non-irradiated, \qty{1e15}{\NIEL} and \qty{1e16}{\NIEL} sensors, normalised to the non-irradiated sensor at \qty{-30}{\celsius}. The sensors have a pixel pitch of \qtyproduct{10 x 10}{\micro\meter}, are of split~4, and were biased at \qty{-1.2}{\volt} with a reset current of \qty{100}{\pico\ampere}.}
    \label{fig:relative_noise}
\end{figure}

Irradiated sensors require cooling to remain operable, and the setup allows measurements over a wide temperature range to determine the limits of operability. Figure~\ref{fig:relative_noise} shows the noise as a function of temperature for a non-irradiated sensor and for sensors irradiated to a fluence of \qty{1e15}{\NIEL} and \qty{1e16}{\NIEL}, measured in a climate chamber. The noise is normalised to that of the non-irradiated sensor at the lowest tested temperature of \qty{-30}{\celsius}. The noise increases with temperature, and it rises more rapidly for the irradiated sensors. The irradiated chips were found to be operable only below a certain temperature: \qty{25}{\celsius} for the \qty{1e15}{\NIEL} sensor and \qty{5}{\celsius} for the \qty{1e16}{\NIEL} sensor.

\subsection{Detection efficiency}
\begin{figure}[htbp]
    \centering
    \includegraphics[width=0.5\linewidth]{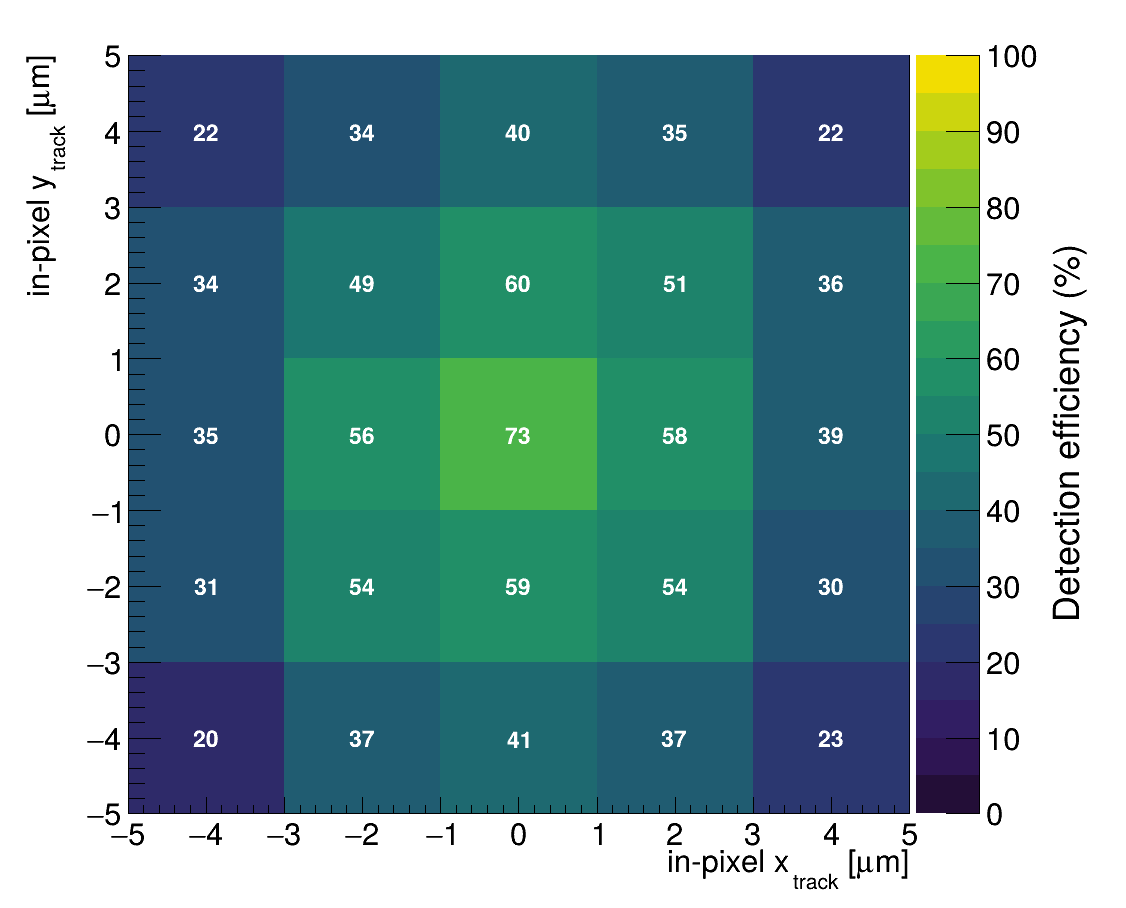}
    \caption{In-pixel efficiency of an APTS irradiated to \qty{1e16}{\NIEL}. The sensor has a pixel pitch of \qtyproduct{10 x 10}{\micro\meter}, is of split~4, was biased at \qty{-4.8}{\volt}, and operated at \qty{-33}{\celsius}. The statistical in-bin uncertainty is \qty{+-4}{\percent}.}

    \label{fig:efficiency_1e16}
\end{figure}

The cooling setup was used in several test beam campaigns with irradiated sensors. Figure~\ref{fig:efficiency_1e16} shows the in-pixel efficiency of a sensor irradiated to \qty{1e16}{\NIEL}, measured at the CERN SPS with a \qty{120}{\giga\electronvolt\per c} hadron beam. The reference tracking telescope consists of six ALPIDE planes~\cite{MAGER2016434} and provides a pointing resolution of approximately \qty{1.7}{\micro\meter} at the device under test.

The in-pixel efficiency peaks at \qty{73+-4}{\percent} directly beneath the collection electrode, which is well below the 99\% typically required for tracking applications. It decreases with increasing distance from the electrode, dropping as low as \qty{20+-4}{\percent} in the pixel corners. This strong position dependence indicates degraded charge collection due to trapping, in addition to the charge sharing with the neighbouring pixel that occurs regardless of irradiation. The doping profile of this variant is not optimised for operation at high fluence. Measurements of other, optimised variants are currently being analysed.

\section{Adjustments to sensor design}
\subsection{Process adjustments}
\begin{figure}[htbp]
    \centering
    \includegraphics[width=0.5\linewidth]{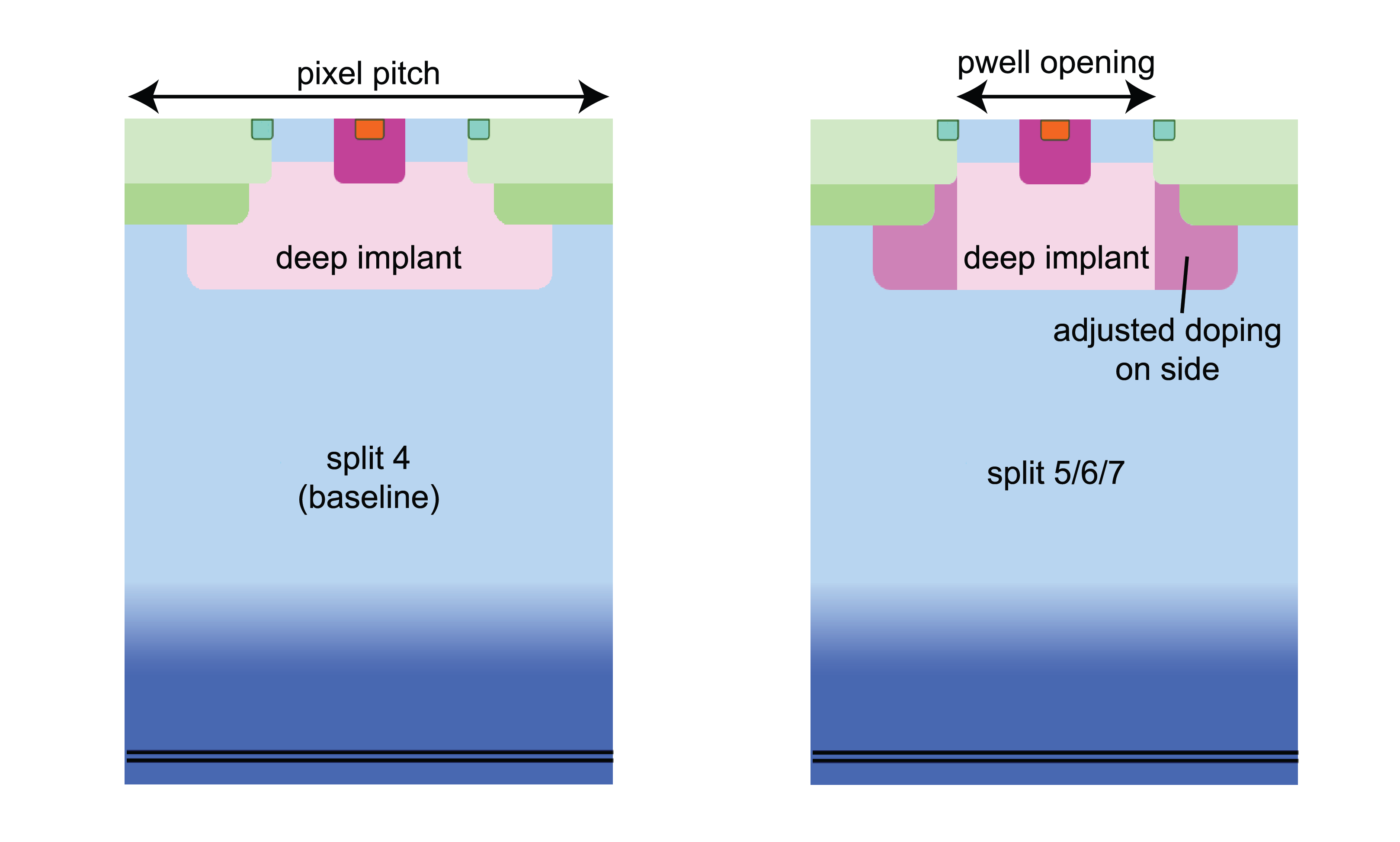}
    \caption{Cross section of a pixel for split~4 (left) and splits~5, 6, and~7 (right).}    
    \label{fig:splits}
\end{figure}

The doping profile of the pixel implant was adjusted to meet different requirements, as summarised in Figure~\ref{fig:splits}. The current baseline, split~4, features a deep implant beneath the collection electrode to enlarge the depleted region, which is absent at the pixel edges to increase the lateral field in that region. In the newest splits, the deep implant is further modified: the doping is increased at its outer edges, which improves charge collection from the sides, while the lower doping beneath the collection electrode keeps the capacitance low.

Splits~5 and 6 were optimised to reduce the capacitance, thereby improving the signal-to-noise ratio. Split~5 is the more conservative design and split~6 the more aggressive. Both are designed to operate at a bias of \qty{-1.2}{\volt} with a target pixel pitch of \qtyproduct{20.8 x 22.8}{\micro\meter}, which suits the needs of the Middle Layers and the Outer Tracker.

Split~7 instead has a doping profile modified for enhanced radiation tolerance, optimised to reduce the charge collection time at the cost of a slightly increased capacitance. It is designed to operate at a bias of \qty{-4}{\volt} with a target pixel pitch of \qtyproduct{10 x 10}{\micro\meter}. Such small pitches require additional adjustments, namely a reduction of the p-well opening to accommodate for the planned circuitry within the pixel. The impact of a smaller p-well opening on performance is studied in the so-called P5 variant.

\subsection{Capacitance}
\begin{figure}[htbp]
    \centering
    \includegraphics[width=0.5\linewidth]{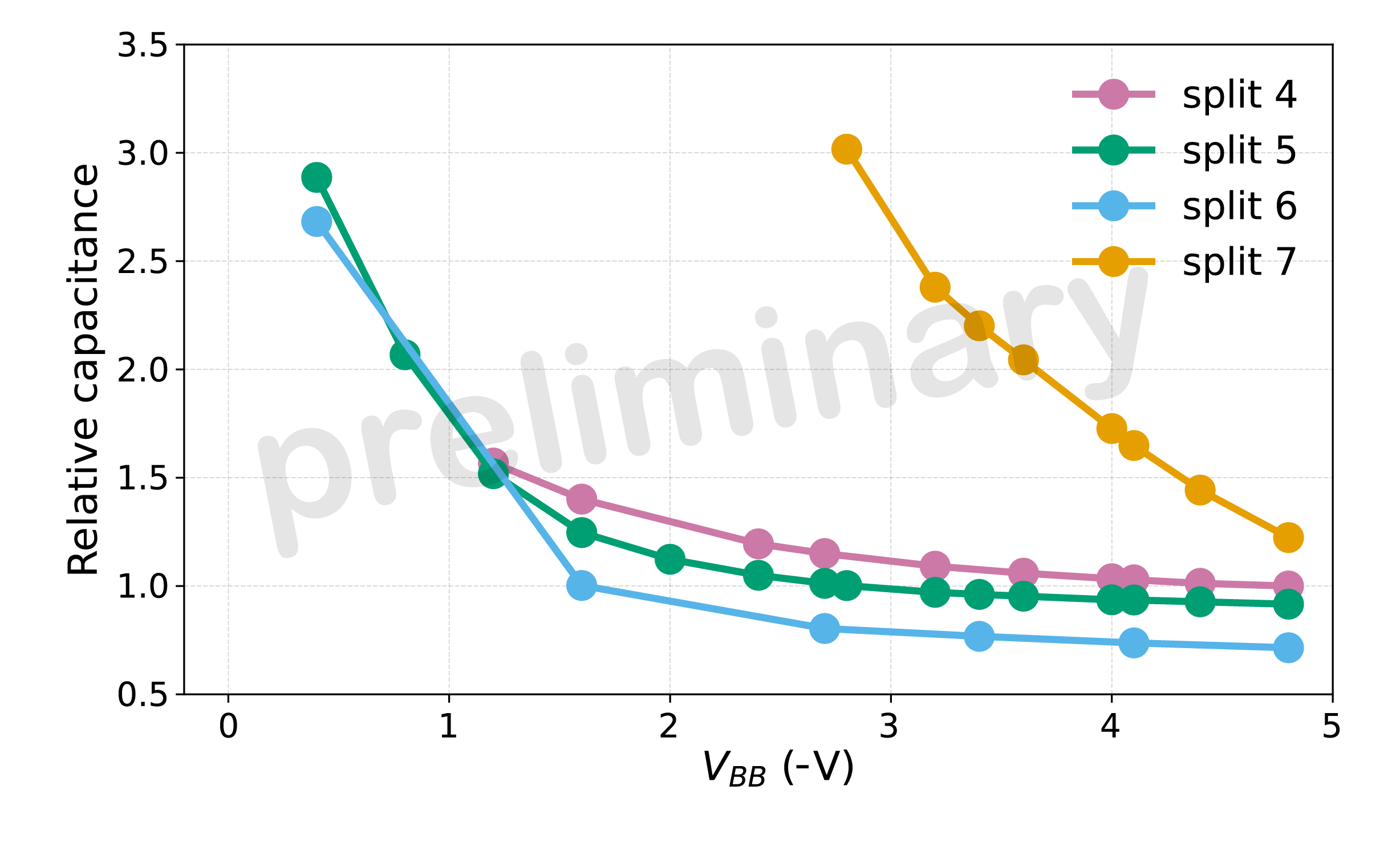}
    \caption{Relative pixel capacitance of different variants as a function of bias voltage. The sensors have a pixel pitch of \qtyproduct{20.8 x 22.8}{\micro\meter}. Uncertainties not displayed.}
    \label{fig:relative_capacitance}
\end{figure}

The capacitance can be determined as $C = Q/V$, using the signal amplitude measured with a ${}^{55}$Fe source. Figure~\ref{fig:relative_capacitance} shows the capacitance as a function of bias voltage, relative to that of split~4 at \qty{-4.8}{\volt}. As designed, splits~5 and~6 have a lower capacitance than split~4, whereas split~7 has a higher one. This is also by design, since split~7 is optimised for radiation tolerance and is expected to outperform the other variants after irradiation.

\subsection{Reduced p-well opening}
\begin{figure}[htbp]
    \centering
    \includegraphics[width=0.5\linewidth]{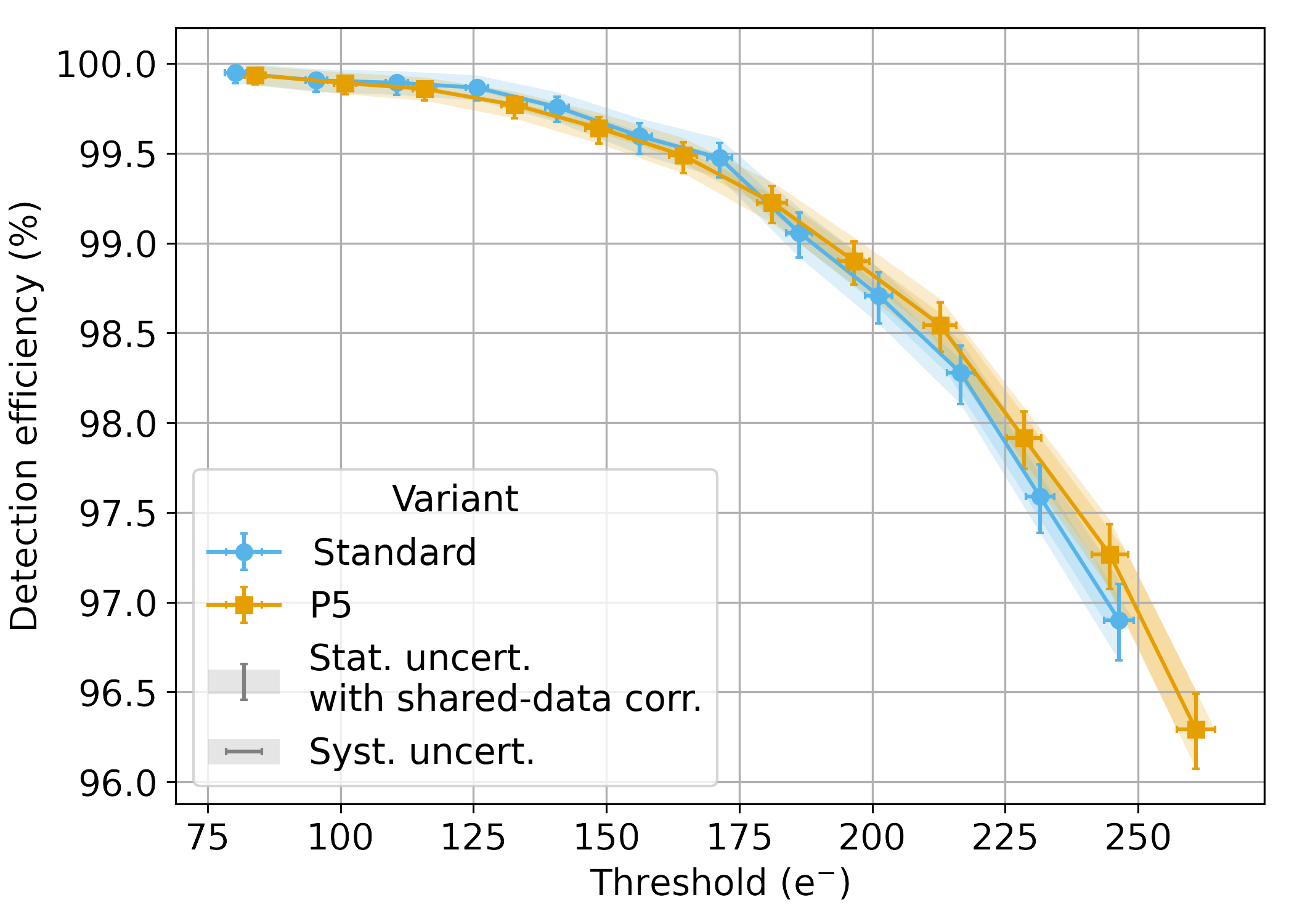}
    \caption{Detection efficiency of the P5 variant, with a reduced p-well opening, compared with the standard p-well geometry. The sensors have a pixel pitch of \qtyproduct{10 x 10}{\micro\meter}, are of split~7, and were biased at \qty{-4.8}{\volt}.}
    \label{fig:g_p5_detectioneff}
\end{figure}

Figure~\ref{fig:g_p5_detectioneff} compares the detection efficiency of the P5 variant with that of the standard p-well geometry. Reducing the p-well opening does not degrade the detection efficiency, which is a promising result for the feasibility of sensors with a smaller pixel pitch.

\section{Summary}
The ALICE~3 upgrade requires low material budget and precise spatial resolution for its tracking and vertexing layers. To meet these requirements, new monolithic active pixel sensor variants have been designed in a \qty{65}{\nano\meter} CMOS imaging process, differing in process modification. The variants are characterised with ${}^{55}$Fe source measurements and test beams at CERN SPS, studying charge collection, detection efficiency, and radiation hardness up to \qty{1e16}{\NIEL} at different temperatures. Preliminary results show capacitances in good agreement with design simulations, while the analysis of the full campaigns is ongoing. These studies and developments will continue in the ALMIRA project, with the first chips based on the dedicated ALMIRA architecture expected in 2027.


\bibliographystyle{JHEP}
\bibliography{biblio.bib}

@article{apts2024,
title = {{Characterization of analogue Monolithic Active Pixel Sensor test structures implemented in a 65 nm CMOS imaging process}},
journal = {Nuclear Instruments and Methods in Physics Research Section A: Accelerators, Spectrometers, Detectors and Associated Equipment},
volume = {1069},
pages = {169896},
year = {2024},
issn = {0168-9002},
doi = {https://doi.org/10.1016/j.nima.2024.169896},
url = {https://www.sciencedirect.com/science/article/pii/S0168900224008222},
author = {Gianluca {Aglieri Rinella} and others},
}

@techreport{scoping2025,
      collaboration = "{ALICE}",
      title         = "{Scoping document for the {ALICE 3} detector}",
      institution   = "CERN",
      reportNumber  = "CERN-LHCC-2025-002, LHCC-G-185",
      address       = "Geneva",
      year          = "2025",
      url           = "https://cds.cern.ch/record/2925455",
}

@techreport{LOI2022,
      collaboration = "ALICE",
      title         = "{Letter of intent for ALICE 3: A next generation heavy-ion
                       experiment at the LHC}",
      institution   = "CERN",
      archivePrefix = "arXiv",
      eprint        = "2211.02491",
      reportNumber  = "CERN-LHCC-2022-009, LHCC-I-038",
      address       = "Geneva",
      year          = "2022",
      url           = "https://cds.cern.ch/record/2803563",
      note          = "202 pages, 103 captioned figures, 19 tables",
}

@misc{triolo2026,
  author       = {Triolo, Andrea Sofia and others},
  title        = {Developments towards the {ALICE} 3 Inner Tracker},
  howpublished = {Oral presentation at the 34th International Workshop on Vertex Detectors (VERTEX 2026)},
  address      = {Stoos, Switzerland},
  year         = {2026},
  month        = jul,
  day          = {21},
  note         = {Presented by A. S. Triolo},
  url          = {https://indico.cern.ch/event/1618157/contributions/7100348/}
}

@misc{dallocco2026,
  author       = {Dall'Occo, Elena and others},
  title        = {Characterisation of pixel chip prototypes for {ALICE} 3},
  howpublished = {Oral presentation at the 34th International Workshop on Vertex Detectors (VERTEX 2026)},
  address      = {Stoos, Switzerland},
  year         = {2026},
  month        = jul,
  day          = {23},
  note         = {Presented by E. Dall'Occo},
  url          = {https://indico.cern.ch/event/1618157/contributions/7100372/}
}

@techreport{its32024,
      collaboration = "{ALICE}",
      title         = "{Technical Design report for the ALICE Inner Tracking
                       System 3 - ITS3 ;  A bent wafer-scale monolithic pixel
                       detector}",
      institution   = "CERN",
      reportNumber  = "CERN-LHCC-2024-003, ALICE-TDR-021",
      address       = "Geneva",
      year          = "2024",
      url           = "https://cds.cern.ch/record/2890181",
}

@article{MAGER2016434,
    title = {{ALPIDE}, the Monolithic Active Pixel Sensor for the {ALICE ITS} upgrade},
    journal = {Nuclear Instruments and Methods in Physics Research Section A: Accelerators, Spectrometers, Detectors and Associated Equipment},
    volume = {824},
    pages = {434-438},
    year = {2016},
    note = {Frontier Detectors for Frontier Physics: Proceedings of the 13th Pisa Meeting on Advanced Detectors},
    issn = {0168-9002},
    doi = {https://doi.org/10.1016/j.nima.2015.09.057},
    url = {https://www.sciencedirect.com/science/article/pii/S0168900215011122},
    author = {M. Mager},
}


\end{document}